\pdfoutput=1
\documentclass[journal]{IEEEtran}
\usepackage[T1]{fontenc}
\usepackage[utf8]{inputenc}
\usepackage{amsmath,amssymb}
\usepackage{graphicx,booktabs,array}
\usepackage{cite}
\usepackage{algorithm,algpseudocode}
\usepackage{microtype}
\usepackage{xcolor}
\usepackage{colortbl}
\usepackage{tikz}
\usetikzlibrary{arrows.meta,calc}
\definecolor{accent}{HTML}{1B5E20}
\definecolor{netblue}{HTML}{1A3A6B}
\usepackage[hidelinks]{hyperref}
\usepackage{orcidlink}
\usepackage{url}
\hypersetup{
  pdftitle={Neural Correction of Importance Sampling for Chronological Adequacy Assessment With Storage},
  pdfauthor={Dogan Urgun and Chanan Singh},
  pdfsubject={Chronological 72-hour expected unserved energy assessment},
  pdfkeywords={Cross-entropy method, importance sampling, energy storage, expected unserved energy, neural networks, resource adequacy}}

\newcommand{\E}{\mathbb{E}}
\newcommand{\logit}{\operatorname{logit}}
\newcommand{\QCE}{Q^{\mathrm{CE}}}
\newcommand{\QNN}{Q^{\mathrm{NN}}}
\newcommand{\Gset}{\mathcal{G}}
\newcommand{\Ktr}{\mathcal{K}_{\mathrm{tr}}}
\newcommand{\Ksel}{\mathcal{K}_{\mathrm{sel}}}
\newcommand{\ch}{\mathrm{ch}}
\newcommand{\dis}{\mathrm{dis}}
\newcommand{\nomgroup}[1]{\par\vspace{2pt}\noindent\textit{#1}\par\vspace{-2pt}}
\algrenewcommand\alglinenumber[1]{\footnotesize #1}
\algrenewcommand\algorithmicrequire{\textbf{Input}}

\newcolumntype{L}[1]{>{\raggedright\arraybackslash}p{#1}}
\newcommand{\tablenote}[2][\columnwidth]{\par\vspace{3pt}\parbox{#1}{\footnotesize #2}}
\begin{document}

\title{Neural Correction of Importance Sampling for Chronological Adequacy Assessment With Storage}

\author{Dogan~Urgun\,\orcidlink{0000-0002-1616-3838},~\IEEEmembership{Member,~IEEE,}
        and~Chanan~Singh\,\orcidlink{0000-0003-1941-1259},~\IEEEmembership{Life~Fellow,~IEEE}%
\thanks{(Corresponding author: Dogan Urgun.)}%
\thanks{D.~Urgun is with the Department of Electrical and Electronics Engineering, Karab\"{u}k University, 78050 Karab\"{u}k, Turkey (e-mail: doganurgun@gmail.com).}%
\thanks{C.~Singh is with the Department of Electrical and Computer Engineering, Texas A\&M University, College Station, TX 77843 USA (e-mail: singh@ece.tamu.edu).}}

\markboth{}{}
\maketitle

\begin{abstract}
Energy storage is increasingly installed in modern power grids, alongside wind and solar generation. It needs to be considered when resource adequacy, the ability to supply demand reliably, is assessed. Because a storage unit can relieve a shortage only if it was charged beforehand, adequacy has to be evaluated hour by hour. This assessment is usually performed by Monte Carlo simulation, but because shortages are rare, numerous outage histories are needed and the computation is expensive. The computation cost is commonly reduced by cross-entropy importance sampling, in which outages are simulated more often and the result is corrected accordingly. However, the outage probabilities are fixed in advance and because they cannot follow the stored energy, efficiency is lost when storage is present. In this paper, a neural correction of cross-entropy importance sampling is proposed. The outage probabilities are adjusted hourly by a neural network according to the system state, while the physical simulation is unchanged and the estimate remains unbiased. The network is trained by minimizing the second moment of the estimate, which requires no labeled data and captures the dependence between hourly losses. The method was evaluated on an adapted RTS-GMLC system. On unseen operating windows, the precision of standard cross-entropy sampling was reached with up to 66\% fewer simulated histories and up to 64\% less computing time, with a significant saving in every condition tested. A single trained network can thus make chronological adequacy assessment with storage substantially cheaper, without retraining.
\end{abstract}

\begin{IEEEkeywords}
Cross-entropy method, energy storage, expected unserved energy, importance sampling, neural networks, resource adequacy.
\end{IEEEkeywords}

\section*{Nomenclature}
\begingroup\small
\addcontentsline{toc}{section}{Nomenclature}
\nomgroup{Indices and Sets}
\begin{IEEEdescription}[\IEEEusemathlabelsep\IEEEsetlabelwidth{$M_2(Q)$\,\,}]
\item[$t$] Hour of the assessment window.
\item[$u$] Later hour of the assessment window, $u\geq t$.
\item[$i$] Simulated history.
\item[$j$] Generator with modeled outages.
\item[$k$] Condition, a window with a storage rating.
\item[$\mathcal{G}$] Set of generators with modeled outages.
\item[$\mathcal{K}_{\mathrm{tr}}$] Set of training conditions.
\item[$\mathcal{K}_{\mathrm{sel}}$] Set of selection conditions.
\end{IEEEdescription}

\nomgroup{Parameters}
\begin{IEEEdescription}[\IEEEusemathlabelsep\IEEEsetlabelwidth{$M_2(Q)$\,\,}]
\item[$T$] Length of the assessment window, 72\,h.
\item[$\Delta t$] Time step, 1\,h.
\item[$\lambda_j$] Failure rate of generator $j$ (1/h).
\item[$\nu_j$] Repair rate of generator $j$ (1/h).
\item[$p_j^{\mathrm f}$] Nominal hourly failure probability of generator $j$.
\item[$p_j^{\mathrm r}$] Nominal hourly repair probability of generator $j$.
\item[$\bar g_{j,t}$] Available power of generator $j$ in hour $t$ (MW).
\item[$\mathbf d_t$] Demand at each bus in hour $t$ (MW).
\item[$\bar{\mathbf f}$] Branch flow limits (MW).
\item[$\bar p^{\mathrm S}$] Power rating of the storage unit (MW).
\item[$\bar E$] Energy capacity of the storage unit (MWh).
\item[$\eta$] One-way efficiency of the storage unit.
\item[$\varepsilon$] Weight of the nominal law in the mixtures.
\item[$\kappa$] Weight of the correction penalty.
\item[$n$] Number of simulated histories.
\end{IEEEdescription}

\nomgroup{Variables}
\begin{IEEEdescription}[\IEEEusemathlabelsep\IEEEsetlabelwidth{$M_2(Q)$\,\,}]
\item[$U_{j,t}$] Availability of generator $j$ after hour $t$.
\item[$E_t$] Stored energy at the end of hour $t$, initially $E_0$ (MWh).
\item[$\mathbf g_t$] Generator outputs in hour $t$ (MW).
\item[$\mathbf s_t$] Load shedding in hour $t$ (MW).
\item[$p_t^{\mathrm{ch}}$] Charging power in hour $t$ (MW).
\item[$p_t^{\mathrm{dis}}$] Discharging power in hour $t$ (MW).
\item[$\ell_t$] Unserved energy in hour $t$ (MWh).
\item[$J$] Unserved energy of one history (MWh).
\end{IEEEdescription}

\nomgroup{Sampling and Estimation}
\begin{IEEEdescription}[\IEEEusemathlabelsep\IEEEsetlabelwidth{$M_2(Q)$\,\,}]
\item[$P$] Nominal law of the outage history.
\item[$P_{\mathbf v}$] Law under the CE vector $\mathbf v$.
\item[$P_{\mathbf h}$] Law corrected by the network.
\item[$Q^{\mathrm{CE}}$] Defensive mixture of $P$ and $P_{\mathbf v}$.
\item[$Q^{\mathrm{NN}}$] Defensive mixture of $P$ and $P_{\mathbf h}$.
\item[$R$] Law of the recorded development histories.
\item[$v_j^{\mathrm f}$] CE failure probability of generator $j$.
\item[$v_j^{\mathrm r}$] CE repair probability of generator $j$.
\item[$v_{j,t}$] CE probability that generator $j$ is unavailable.
\item[$h_{j,t}$] Corrected probability that generator $j$ is unavailable.
\item[$\delta_{j,t}$] Log-odds correction, $|\delta_{j,t}|\leq\log 2$.
\item[$\phi_\theta$] Neural network with parameters $\theta$.
\item[$W_t^Q$] Likelihood ratio of the first $t$ hours, $P$ to $Q$ ($W_t^R$ for $R$).
\item[$Y^Q$] Weighted unserved energy of one history.
\item[$\mu$] Conditional 72-hour EUE (MWh).
\item[$M_2(Q)$] Second moment of $Y^Q$ under $Q$.
\item[$V(Q)$] Variance of $Y^Q$ under $Q$.
\item[$Z^Q_R$] Off-policy estimate of $M_2(Q)$ from one history recorded under $R$.
\end{IEEEdescription}
\endgroup

\section{Introduction}
\IEEEPARstart{R}{esource} adequacy assessment is used to determine whether enough generation and storage will be available to supply demand reliably~\cite{singh2019book}. In power systems with a growing share of energy storage, this assessment is complicated by the time dependence of storage. A shortfall can be covered by a storage unit only if sufficient energy has been stored in the preceding hours, so the sequence of operating conditions has to be represented~\cite{esig2021}.

This change is already visible in industry practice. On the North American bulk power system, the on-peak capacity of battery storage rose from 8.6\,GW to 23.3\,GW within one year, and battery and solar projects now account for about two-thirds of planned resource additions~\cite{nerc2025ltra}. It has been noted by NERC that traditional capacity-based adequacy criteria were not designed to capture the duration and timing of energy shortfalls in a system with such energy-constrained resources. Its adequacy assessments are therefore based on probabilistic simulation over all hours, with expected unserved energy (EUE) as a risk metric~\cite{nerc2025ltra}. A similar conclusion has been drawn by EPRI in a review of adequacy assessment tools~\cite{epri_tools}. In methods in which each hour is sampled independently of the others, the operation of storage cannot be represented accurately. Chronological Monte Carlo (MC) simulation is therefore preferred, because the outages of generators and the state of charge of storage are followed from one hour to the next~\cite{epri_tools}.

\begin{figure*}[!t]
\centering
\begin{tikzpicture}[
  font=\footnotesize, line width=0.5pt, >={Latex[length=1.6mm,width=1.2mm]},
  box/.style={draw, rounded corners=1.2mm, align=center, minimum height=9.5mm,
              text width=#1, inner sep=1.2mm, fill=white},
  box/.default=26mm,
  net/.style={box=#1, draw=accent, line width=1.1pt},
  net/.default=26mm,
  phys/.style={box=#1, fill=black!8},
  phys/.default=26mm,
  flow/.style={->, line width=0.6pt},
  lbl/.style={font=\scriptsize\itshape}]

\node[box]  (a1) at (1.6,0)  {\textbf{CE vectors}\\[0.6mm] $\mathbf v_k$ for each condition};
\node[box]  (a2) at (5.6,0)  {\textbf{Recorded histories}\\[0.6mm] sampled under $R_k$};
\node[box]  (a3) at (9.6,0) {\textbf{Training}\\[0.6mm] \mbox{$\min_\theta\,\mathcal L(\theta)$}};
\node[net]  (a4) at (13.6,0) {\textbf{Frozen network}\\[0.6mm] $\phi_\theta$};
\draw[flow] (a1) -- (a2);
\draw[flow] (a2) -- (a3);
\draw[flow] (a3) -- (a4);

\node[box]       (b1) at (1.6,-1.9)  {\textbf{System state}\\[0.6mm] $U_{t-1}$, $E_{t-1}$, profiles};
\node[net=37mm]  (b2) at (6.0,-1.9)   {\textbf{Corrected outage probability}\\[0.6mm] \mbox{$h_{j,t}=\sigma\big(\logit v_{j,t}+\delta_{j,t}\big)$}};
\node[box]       (b3) at (10.0,-1.9)  {\textbf{Outage sampling}\\[0.6mm] \mbox{$U_{j,t}\sim h_{j,t}$}};
\node[phys]      (b4) at (13.6,-1.9) {\textbf{DC dispatch}\\[0.6mm] $\ell_t$, $E_t$};
\node[box=38mm, minimum height=9.5mm, line width=0.9pt] (out) at (10.0,-3.55)
  {\textbf{EUE estimate}\\[0.4mm] \mbox{$\widehat\mu=\frac1n\sum_i\sum_t \ell_{i,t}\,W_{i,t}$}};
\draw[flow] (b1) -- (b2);
\draw[flow] (b2) -- (b3);
\draw[flow] (b3) -- (b4);
\coordinate (s) at ($(b4.south)+(0,-0.35)$);
\draw[line width=0.6pt] (b4.south) -- (s);
\fill (s) circle (0.6mm);
\draw[flow] (s) |- node[pos=0.75, above, lbl] {weighted loss} (out.east);

\draw[flow, rounded corners=1mm] (s) -| node[pos=0.25, above, lbl] {} ($(b1.south)+(0,-0.05)$);
\node[lbl, anchor=south] at ($(b1.south)+(1.55,-0.35)$) {next hour $t+1$};
\draw[flow, draw=accent, line width=1.1pt] (a4.south) -- ++(0,-0.4) -| ($(b2.north)+(1.2,0)$);

\node[font=\footnotesize\bfseries] at (-0.45,0) {(a)};
\node[font=\footnotesize\bfseries] at (-0.45,-1.9) {(b)};
\end{tikzpicture}
\caption{Overview of the proposed method. (a) Offline training, performed once. (b) Hourly assessment loop with network-corrected CE outage probabilities.}
\label{fig:overview}
\end{figure*}
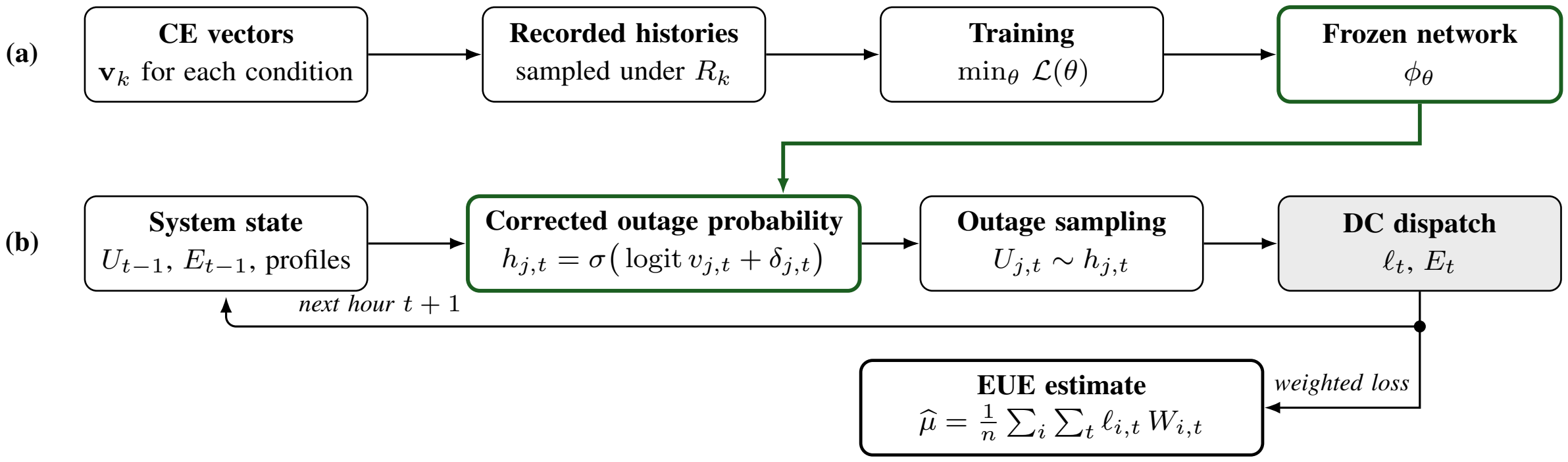

The accuracy of chronological MC simulation is, however, obtained at a high computational cost. In this approach, many possible histories of generator outages are sampled, the system is operated hour by hour in each history, and EUE is estimated as the average amount of demand that cannot be supplied~\cite{singh2019book}. Because shortages are rare, most sampled histories contain no shortage at all, and a very large number of histories is needed for an accurate estimate. This computational demand has been identified as an obstacle to the practical use of chronological MC simulation in adequacy studies~\cite{leibowicz2024}. The same concern has been raised at the regulatory level, where the European resource adequacy assessment has been described by ACER as a computationally intensive task and simplifications have been requested to reduce its complexity~\cite{acer2025}. The burden is increased further by storage, because many acceleration methods developed for non-sequential simulation cannot be used when the hours are coupled~\cite{cai2023}.

A common way to reduce the number of required histories is importance sampling (IS). In IS, outages are made more likely during the simulation, so that informative histories with shortages are sampled more often, and each result is then weighted to correct for this change. The cross-entropy (CE) method~\cite{deboer2005} is widely used to choose these modified outage probabilities. In power systems, it was first applied to generating-capacity assessment~\cite{leitedasilva2010} and was later extended to sequential assessment~\cite{gonzalez2011} and to systems with storage~\cite{cai2023}. Machine learning has also been used to accelerate reliability evaluation, mainly by classifying sampled states so that fewer optimization problems have to be solved~\cite{urgun2020}.

In current CE methods, however, the modified outage probabilities are fixed before the simulation starts. They do not change with the stored energy, with the status of other generators or with the demand of the coming hours, although the consequence of an outage depends on exactly these factors. Sampling probabilities that adapt to the system state are possible in principle~\cite{ridder2011}, but fitting them anew for every assessment would be costly. Moreover, a learned sampler must be trained for the estimator that is actually used, which is not straightforward in chronological simulation, where the training data are generated with a different sampler.

To overcome these limitations, a neural correction of CE importance sampling is proposed in this paper. A CE vector is first prepared for each assessment condition in the usual way. The CE sampling probabilities are then adjusted at every simulated hour by a single small network, which is trained only once, according to the current generator availability, the stored energy, the storage ratings and the known demand and renewable profiles. Only the sampling of outages is changed, whereas the generators still fail and are repaired independently in the physical model. Each sampled history is evaluated with the full physical model, and the change of sampling probabilities is corrected exactly, so that the EUE estimate remains unbiased. The overall structure of the proposed method is shown in Fig.~\ref{fig:overview}. In the upper part of the figure, the network is trained once from simulated histories. In the lower part, the trained network is applied at every hour of the assessment. The contributions of this study are as follows.
\begin{enumerate}
\item To the best of the authors' knowledge, this is the first study in which the sampling distribution of CE importance sampling is corrected by a neural network for chronological adequacy assessment with storage.
\item A second-moment training objective is introduced for adequacy assessment. With this objective, the network is trained from previously simulated histories without labels of future outcomes, and the dependence between losses in different hours is retained.
\item One trained network is shown to remain effective across operating dates and storage ratings without retraining. The cost of training is thereby shared among many assessments.
\end{enumerate}
To support reproducibility, the code and data are publicly available at \url{https://github.com/DoganUrgun/neural-ce-adequacy}.

The remainder of this paper is organized as follows. Related work is reviewed in Section~\ref{sec:related}, and the simulation model and the estimator are defined in Section~\ref{sec:problem}. The proposed correction and its training are presented in Section~\ref{sec:method}. The experiments and their results are presented in Section~\ref{sec:setup}, the limitations are discussed in Section~\ref{sec:discussion}, and conclusions are drawn in Section~\ref{sec:conclusion}.

\section{Related Work}\label{sec:related}
The proposed method builds on three pieces of research, namely the acceleration of MC simulation for adequacy assessment, the use of learning in reliability evaluation, and sampling distributions that depend on the system state. These are reviewed in turn below.

\subsection{Monte Carlo Acceleration in Adequacy Assessment}
Many techniques have been developed to reduce the time of MC adequacy assessment, and an overview is given in~\cite{singh2019book}. In state-space pruning, for example, sampling is concentrated on the regions of the state space in which shortages are likely~\cite{singhmitra1997}. Importance sampling has become the most widely used alternative. The CE method, introduced as a general approach to rare-event simulation~\cite{deboer2005}, was first applied to generating-capacity reliability in~\cite{leitedasilva2010}, where the sampling parameters were optimized to minimize the simulation effort. It was then extended to sequential simulation with time-dependent sources~\cite{gonzalez2011}, to short-term composite reliability~\cite{wang2013} and to contingency evaluation~\cite{zhao2019}. More recently, storage was included in~\cite{cai2023}, where load-curve parameters were optimized in a pre-simulation stage, and CE was combined with importance resampling~\cite{bjerkebaek2024}. In all of these methods, the sampling parameters are fixed once they have been prepared, and the CE comparator used in this paper follows the same principle. The adequacy contribution of storage also depends on how the storage is operated, and a real-time redispatch method that preserves market-driven storage schedules has been proposed in~\cite{dratsas2024}. In the present study, a single reliability-oriented operating policy is used, and the effect of the policy on the EUE is not investigated.

\subsection{Learning-Assisted Reliability Evaluation}
Learning methods have been introduced into reliability evaluation mainly to reduce the cost of evaluating each sampled state. In~\cite{urgun2020}, multilabel radial basis function networks were combined with IS to classify composite-system states, so that an optimal power flow was not required for every sample. Similarly, a convolutional network was used in~\cite{somchit2026} to classify failure states in CE-assisted MC simulation. In both cases, the sampling distribution itself is not changed by the network. The opposite role is taken in the present method, in which only the sampling probabilities are changed by the network, and every history is still evaluated with the physical model.

\subsection{State-Dependent and Variance-Oriented Sampling}
Outside power systems, sampling distributions that change with the state of a trajectory have been studied more widely. They were developed within minimum-CE IS in~\cite{ridder2011}, and neural changes of measure have been learned through stochastic optimal control~\cite{benhammouda2023}. In sequential decision problems, each reward is often weighted by the likelihood ratio up to its own time, which is known as per-decision IS~\cite{precup2000}. Sampling policies have been optimized for the variance of such estimators~\cite{hanna2024}, and offline data have been used for their design~\cite{liuzhang2024}. These ideas are adapted here to chronological adequacy assessment. Because per-decision weighting does not guarantee a lower variance than whole-history weighting in general~\cite{liubacon2020}, the same estimator is used for both compared samplers, so that they differ only in their sampling probabilities.

\section{Problem Formulation}\label{sec:problem}
Before the proposed correction is introduced, the assessment problem is defined in this section. The simulated system and its operation are described first, and the estimator whose accuracy is to be improved is then given.

\subsection{Assessment Condition and Chronological Model}
An assessment condition $k$ is specified by $T=72$ one-hour intervals, fixed demand and renewable profiles at each bus, network and reliability parameters, storage ratings and the initial state. All generators are initially available, and the storage unit initially holds half of its energy capacity. Randomness is introduced only by generator failures and repairs, and forecast errors are not sampled.

The set of generators with modeled outages is denoted by $\Gset$. Their availability after the transitions of hour $t$ is denoted by $U_t\in\{0,1\}^{|\Gset|}$, where $U_{j,t}=1$ indicates that generator $j$ is available and $U_0=\mathbf 1$, and the stored energy at the end of hour $t$ is denoted by $E_t$. In each hour, availability is first sampled from $U_{t-1}$, and the system is then dispatched with $U_t$, the incoming energy $E_{t-1}$ and the current profiles, which yields the unserved energy $\ell_t\geq0$ and the new energy $E_t$.

\subsection{Generator Failures and Repairs}
Each generator $j\in\Gset$ is represented by a two-state continuous-time Markov chain with failure rate $\lambda_j=1/\mathrm{MTTF}_j$ and repair rate $\nu_j=1/\mathrm{MTTR}_j$. Its exact one-hour failure and repair probabilities are
\begin{equation}
p_j^{\mathrm f}=\frac{\lambda_j\gamma_j}{\lambda_j+\nu_j},\qquad
p_j^{\mathrm r}=\frac{\nu_j\gamma_j}{\lambda_j+\nu_j},
\label{eq:transitions}
\end{equation}
where $\gamma_j=1-e^{-(\lambda_j+\nu_j)\Delta t}$ and $\Delta t=1$\,h. The nominal probability that generator $j$ is unavailable after hour $t$ is therefore given by $p_{j,t}=p_j^{\mathrm f}$ if $U_{j,t-1}=1$ and by $p_{j,t}=1-p_j^{\mathrm r}$ otherwise. Transitions are conditionally independent across generators, although their consequences are coupled through dispatch and storage. Generators without modeled outages remain available. Within-hour status changes, transmission outages, correlated failures and maintenance are not represented.

\subsection{Network and Storage Dispatch}
The network is represented by a DC power flow model, in which losses and reactive power are neglected. With $\mathbf A$ the bus--branch incidence matrix, $\mathbf A_{\mathrm g}$ the generator--bus incidence matrix, $\mathbf B$ the diagonal matrix of branch susceptances, $\boldsymbol\vartheta_t$ the bus angles, $\mathbf f_t$ the branch flows and $\mathbf e_{\mathrm S}$ the indicator vector of the storage bus, the dispatch in hour $t$ is subject to
{\allowdisplaybreaks
\begin{subequations}\label{eq:dispatch}
\begin{align}
&\mathbf A_{\mathrm g}\mathbf g_t+\mathbf s_t+\mathbf e_{\mathrm S}\big(p_t^{\dis}-p_t^{\ch}\big)-\mathbf A\mathbf f_t=\mathbf d_t, \label{eq:balance}\\
&\mathbf f_t=\mathbf B\mathbf A^{\top}\boldsymbol\vartheta_t,\qquad |\mathbf f_t|\leq\bar{\mathbf f}, \label{eq:flows}\\
&0\leq g_{j,t}\leq U_{j,t}\,\bar g_{j,t}, \label{eq:genlim}\\
&\mathbf 0\leq\mathbf s_t\leq\mathbf d_t, \label{eq:shedlim}\\
&E_t=E_{t-1}+\eta\,p_t^{\ch}\Delta t-p_t^{\dis}\Delta t/\eta, \label{eq:energy}\\
&0\leq p_t^{\ch}\leq\min\big\{\bar p^{\mathrm S},\,(\bar E-E_{t-1})/(\eta\Delta t)\big\}, \label{eq:chlim}\\
&0\leq p_t^{\dis}\leq\min\big\{\bar p^{\mathrm S},\,\eta E_{t-1}/\Delta t\big\}, \label{eq:dislim}
\end{align}
\end{subequations}}
where $U_{j,t}\equiv1$ for generators without modeled outages. One reference angle is fixed, generation may be curtailed, and the hourly loss is $\ell_t=\Delta t\,\mathbf 1^{\top}\mathbf s_t$.

In each hour, three linear programs with prioritized objectives are solved in sequence, which is known as lexicographic optimization~\cite{marler2004},
\begin{subequations}\label{eq:lexi}
\begin{align}
\sigma_t^\star&=\min\ \mathbf 1^{\top}\mathbf s_t, \label{eq:lp1}\\
E_t^\star&=\max\ E_t\quad\text{s.t. }\mathbf 1^{\top}\mathbf s_t=\sigma_t^\star, \label{eq:lp2}\\
&\hphantom{{}={}}\min\ p_t^{\ch}+p_t^{\dis}\quad\text{s.t. }\mathbf 1^{\top}\mathbf s_t=\sigma_t^\star,\ E_t=E_t^\star, \label{eq:lp3}
\end{align}
\end{subequations}
each subject to~\eqref{eq:dispatch}. Shedding is minimized first because adequacy has priority, the stored energy is then maximized to keep energy for later hours, and the throughput is minimized last to exclude simultaneous charging and discharging. The priorities are thereby enforced exactly, without weighting factors.

This reliability-oriented policy is causal, as it uses only the current state and the profiles of the current hour. The loss of each hour therefore depends only on the outages up to that hour, which is the property required by the estimator in Section~\ref{sec:estimator}, and other storage policies can be used provided that they do not anticipate future outages. Unit commitment, ramping limits, minimum generation and voltage constraints are not modeled. Because this physical model is shared by both samplers, both estimate the same EUE and differ only in how outages are sampled.

\subsection{Target and Estimator}\label{sec:estimator}
This subsection defines the quantity to be estimated and the estimator that is used with every sampler.

The nominal law of the outage history is denoted by $P$, and $P(U_{1:t})$ denotes the probability of the outages of the first $t$ hours. Because the generators are independent two-state chains,
\begin{equation}
P(U_{1:t})=\prod_{\tau=1}^{t}\prod_{j\in\Gset}p_{j,\tau}^{\,1-U_{j,\tau}}\big(1-p_{j,\tau}\big)^{U_{j,\tau}}.
\label{eq:pathprob}
\end{equation}
The target is the EUE of the window,
\begin{equation}
\mu=\E_P[J],\qquad J=\sum_{t=1}^{T}\ell_t,
\label{eq:target}
\end{equation}
in MWh, which is the expected unserved energy of this 72-hour window rather than an annual index.

In static IS, a system state is sampled with distorted unavailabilities, and the loss-of-load indicator is multiplied by the likelihood ratio between the original and the distorted distribution~\cite{leitedasilva2010}, \cite{urgun2020}. In chronological IS, the outage history is sampled from a modified law $Q$, and the likelihood ratio of the first $t$ hours is $W_t^Q=P(U_{1:t})/Q(U_{1:t})$. Because the loss of hour $t$ depends only on the outages up to hour $t$, it is weighted by $W_t^Q$ rather than by the ratio of the complete history, which is known as per-decision IS~\cite{precup2000}. The EUE estimate from $n$ independent histories drawn from $Q$ is
\begin{equation}
\widehat\mu^Q=\frac1n\sum_{i=1}^{n}Y_i^Q,\qquad
Y_i^Q=\sum_{t=1}^{T}\ell_{i,t}\,W_{i,t}^Q.
\label{eq:estimator}
\end{equation}
For a single hour, \eqref{eq:estimator} coincides with the static estimator of~\cite{leitedasilva2010}, \cite{urgun2020}, with the unserved energy in place of the loss-of-load indicator.

Two properties of this estimator are used throughout. First, $\widehat\mu^Q$ is unbiased for any law $Q$ that can generate every outage history that is possible under $P$~\cite[Th.~9.1 and Sec.~9.8]{owen2013}. A poorly trained network can therefore increase the variance of the estimate, but it cannot bias it. Second, if $Q$ is a defensive mixture with nominal weight $\varepsilon$, from which one component is drawn for the whole history (Section~\ref{sec:mixture}), no weight exceeds $1/\varepsilon$~\cite{hesterberg1995}, \cite[Sec.~9.11]{owen2013}, so the variance is always finite. Because both compared samplers are unbiased, their efficiency is determined only by their variances $V(Q)=M_2(Q)-\mu^2$, with $M_2(Q)=\E_Q[(Y^Q)^2]$.

\section{Proposed Method}\label{sec:method}
The estimator of Section~\ref{sec:problem} is unbiased for any valid sampling law, but its accuracy depends strongly on the sampling probabilities. The method is built in three steps. A CE sampler is first prepared for each condition, as in established sequential CE methods (Section~\ref{sec:ce}). To keep the weights bounded, each sampler is then mixed with the nominal law (Section~\ref{sec:mixture}). Finally, the CE sampling probabilities are corrected by a neural network that is trained once and reused for all conditions (Section~\ref{sec:nn}).

\begin{figure*}[!t]
\centering
\begin{tikzpicture}[
  font=\footnotesize, line width=0.5pt, >={Latex[length=1.5mm,width=1.1mm]},
  box/.style={draw, rounded corners=1mm, align=center, minimum height=13.5mm,
              text width=#1, inner sep=1mm, fill=white},
  box/.default=25mm,
  net/.style={box=#1, draw=netblue, line width=1.0pt},
  net/.default=25mm,
  out/.style={box=#1, draw=accent, line width=1.1pt},
  out/.default=25mm,
  dense/.style={draw=netblue, line width=0.8pt, fill=netblue!7, rounded corners=0.8mm,
                align=center, minimum height=13.5mm, text width=12.5mm, inner sep=0.6mm},
  flow/.style={->, line width=0.6pt},
  grad/.style={->, dashed, draw=netblue, line width=0.9pt},
  head/.style={font=\footnotesize\bfseries, anchor=west},
  d/.style={font=\scriptsize}]

\node[head] at (-1.4,2.12) {(a) Training};

\node[box=25mm] (data) at (0,0.95)
  {\textbf{Recorded CE histories}\\[0.5mm]{\scriptsize outages, losses, weights\\ of training conditions}};
\node[net] (fw) at (3.1,0.95)
  {\textbf{Network}\\[0.5mm]{\scriptsize corrected probabilities\\ for every recorded hour}};
\node[box] (cw) at (6.2,0.95)
  {\textbf{Re-weighting}\\[0.5mm]{\scriptsize weights under the\\ corrected sampler~\eqref{eq:prefixdensity}}};
\node[box] (sm) at (9.3,0.95)
  {\textbf{Variance estimate}\\[0.5mm]{\scriptsize second moment of\\ the EUE estimate~\eqref{eq:m2}}};
\node[box] (ls) at (12.4,0.95)
  {\textbf{Loss}\\[0.5mm]{\scriptsize variance relative to CE,\\ plus penalty~\eqref{eq:loss}}};
\draw[flow] (data) -- (fw);
\draw[flow] (fw) -- (cw);
\draw[flow] (cw) -- (sm);
\draw[flow] (sm) -- (ls);
\draw[grad] (ls.south) -- ++(0,-0.45) -| node[pos=0.25, below, d, text=netblue] {parameter update, repeated over epochs} (fw.south);

\node[box=20mm] (sel) at (15.35,0.95)
  {\textbf{Selection}\\[0.5mm]{\scriptsize best version on a\\ held-out date}};
\draw[flow] (ls) -- (sel);

\node[head] at (-1.4,-1.75) {(b) Assessment};

\node[box=25mm, inner sep=1.2mm] (in) at (0,-3.6)
  {\textbf{Input vector} $\mathbf z_t$\\[0.8mm]
   {\scriptsize\renewcommand{\arraystretch}{1.05}%
    \begin{tabular}{@{}l@{\hspace{4mm}}r@{}}
    physical state & 28\\
    availability & 93\\
    CE vector & 186\\
    demand profile & 48\\[0.3mm]
    \hline\noalign{\vskip 0.4mm}
    \textbf{total} & \textbf{355}
    \end{tabular}}};
\node[dense] (d1) at (2.85,-3.6) {Dense\\ 355$\to$32\\ tanh};
\node[dense] (d2) at (4.5,-3.6) {Dense\\ 32$\to$16\\ tanh};
\node[dense] (d3) at (6.15,-3.6) {Dense\\ 16$\to$93\\ linear};
\node[dense] (d4) at (7.8,-3.6) {Bound\\ $\log 2\,{\cdot}$\\ $\tanh(\cdot)$};
\draw[flow] (in) -- (d1);
\draw[flow] (d1) -- (d2);
\draw[flow] (d2) -- (d3);
\draw[flow] (d3) -- (d4);
\draw[draw=netblue, line width=1.0pt, rounded corners=1.5mm] (2.05,-4.55) rectangle (8.6,-2.65);
\node[d, text=netblue, anchor=south] at (5.3,-2.65) {frozen network $\phi_\theta$ (13{,}501 parameters)};

\node[box=30mm, minimum height=9mm, fill=black!4] (ce) at (11.45,-1.62)
  {\textbf{CE outage probability}\\[0.2mm]{\scriptsize fixed for the condition}};
\node[out=37mm] (hp) at (11.45,-3.6)
  {\textbf{Corrected outage probability}\\[1mm]
   \mbox{$h_{j,t}=\sigma\big(\logit v_{j,t}+\delta_{j,t}\big)$}\\[0.8mm]
   {\scriptsize for each generator $j$~\eqref{eq:correction}}};
\draw[flow] (ce) -- node[right, d] {$v_{j,t}$} (hp);
\draw[flow] (d4.east |- hp) -- node[above, d] {$\delta_{j,t}$} (hp);
\node[box=22mm] (sp) at (15.45,-3.6)
  {\textbf{Outage sampling}\\[0.5mm]{\scriptsize mixture with the\\ nominal law~\eqref{eq:mixtures}}};
\draw[flow] (hp) -- (sp);
\end{tikzpicture}
\caption{Neural correction of CE sampling. (a) Training on recorded CE histories, performed once. (b) Use of the frozen network in every simulated hour of the assessment. Solid arrows show the computation, and the dashed arrow shows the update of the network parameters.}
\label{fig:nn}
\end{figure*}
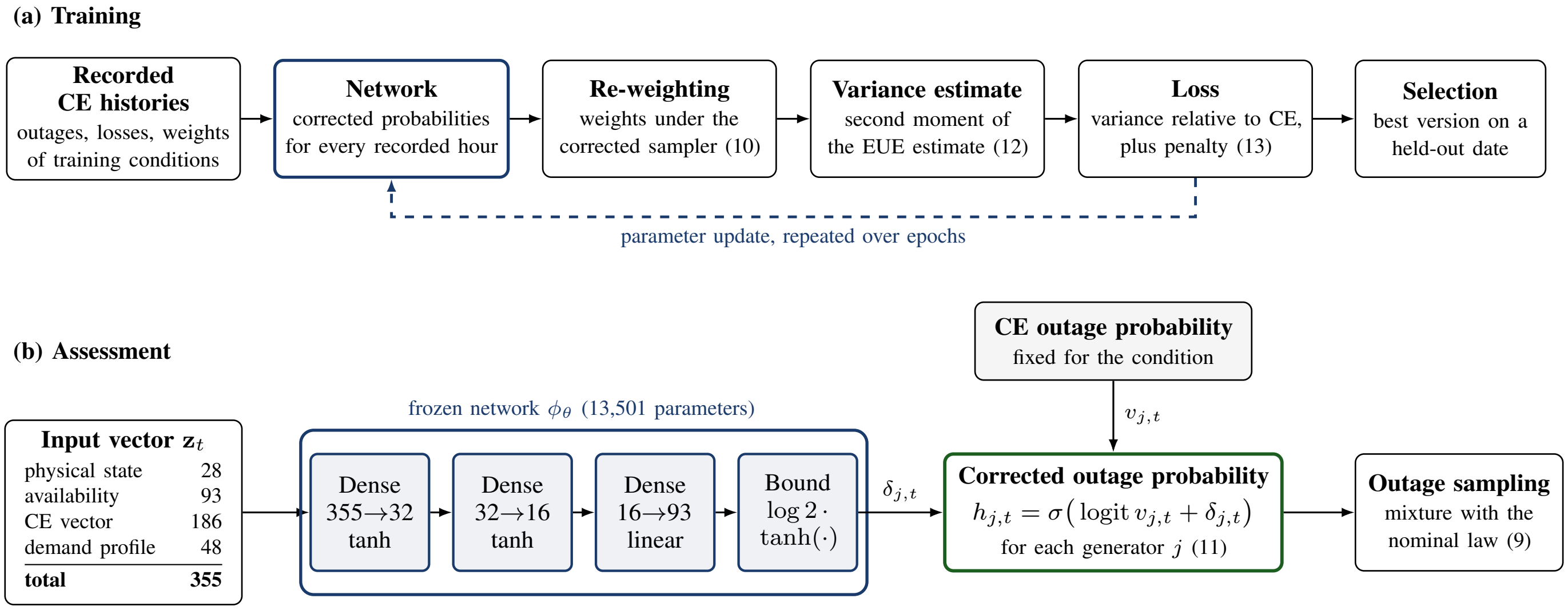

\subsection{CE Sampling for Chronological Simulation}\label{sec:ce}
The CE baseline follows the sequential CE approach of~\cite{gonzalez2011}, in which the transition parameters of the generators are distorted and the chronological simulation is corrected by the likelihood ratio. The CE vector $\mathbf v=\{v_j^{\mathrm f},v_j^{\mathrm r}\}_{j\in\Gset}$ replaces $p_j^{\mathrm f}$ and $p_j^{\mathrm r}$ in~\eqref{eq:transitions}, so that the CE probability that generator $j$ is unavailable after hour $t$ is
\begin{equation}
v_{j,t}=\begin{cases}v_j^{\mathrm f}, & U_{j,t-1}=1,\\ 1-v_j^{\mathrm r}, & U_{j,t-1}=0,\end{cases}
\label{eq:ceprob}
\end{equation}
and the resulting law of the outage history is denoted by $P_{\mathbf v}$.

Two aspects differ from~\cite{gonzalez2011}, because with storage the loss depends on the order of the outages and not only on the current state. First, $\mathbf v$ is fitted directly on chronological 72-hour histories rather than on non-sequential states at peak load. Second, both the failure and the repair probabilities are distorted, and each history is weighted by its unserved energy rather than by the loss-of-load indicator, so that the EUE is targeted. For histories $i$ recorded under a known law $R$, the update then has the familiar closed form of~\cite{leitedasilva2010}, \cite{urgun2020},
\begin{equation}
v_j^{\mathrm f}=\frac{\sum_i a_i\,n_{ij}^{\mathrm f}}{\sum_i a_i\,T_{ij}^{\mathrm{up}}},\qquad
v_j^{\mathrm r}=\frac{\sum_i a_i\,n_{ij}^{\mathrm r}}{\sum_i a_i\,T_{ij}^{\mathrm{dn}}},
\label{eq:ceupdate}
\end{equation}
where $a_i=J_iW_{i,T}^R$, $n_{ij}^{\mathrm f}$ and $n_{ij}^{\mathrm r}$ are the numbers of failures and repairs of generator $j$ in history $i$, and $T_{ij}^{\mathrm{up}}$ and $T_{ij}^{\mathrm{dn}}$ are the numbers of hours that it begins in and out of service. The CE failure probability is thus the weighted number of failures divided by the weighted number of hours in service.

As in~\cite{gonzalez2011}, $\mathbf v$ is fitted in stages, each using histories sampled with the vector of the previous stage, starting from the nominal probabilities. In~\eqref{eq:ceupdate}, each history is weighted as a whole. Alternatively, each hourly loss can be weighted by its own likelihood ratio, as in the estimator~\eqref{eq:estimator}~\cite{precup2000}, with the failures and repairs after that hour replaced by their expected values under the nominal law~\cite{casella1996}. Because a loss at hour $t$ is not affected by outages after hour $t$, this version removes their random contribution from the fit, and both versions target the same CE vector. Three safeguards stabilize each stage. A stage is accepted only if enough histories with unserved energy contribute and no single history dominates the weights. Each probability is updated only if enough histories inform it, and it is shrunk toward its nominal value according to its effective number of weighted histories $e$. Finally, each stage moves only part of the way toward the new estimate, and its change is limited for each probability and for the complete history, the latter measured by the KL divergence that CE minimizes~\cite{deboer2005}. These safeguards apply only to the fitting of $\mathbf v$, whereas the mixture of Section~\ref{sec:mixture} is applied when histories are sampled. The settings are listed in Table~\ref{tab:settings}.

\begin{table}[!ht]
\caption{Settings of the Components in Fig.~\ref{fig:nn}}
\label{tab:settings}
\centering\footnotesize
\setlength{\tabcolsep}{4pt}
\renewcommand{\arraystretch}{1.08}
\begin{tabular}{@{}L{52mm}L{28mm}@{}}
\toprule
Component and setting & Value\\
\midrule
\multicolumn{2}{@{}l}{\textit{Loss (Fig.~\ref{fig:nn}a)}}\\
Penalty weight $\kappa$ & $0.01$\\
\addlinespace[2pt]
\multicolumn{2}{@{}l}{\textit{Parameter update (Fig.~\ref{fig:nn}a)}}\\
Optimizer, learning rate & Adam, $10^{-3}$\\
\addlinespace[2pt]
\multicolumn{2}{@{}l}{\textit{Selection (Fig.~\ref{fig:nn}a)}}\\
Checkpoint interval, early stopping & 5, 40 epochs\\
Maximum number of epochs & 120\\
\midrule
\multicolumn{2}{@{}l}{\textit{CE outage probability (Fig.~\ref{fig:nn}b, Section~\ref{sec:ce})}}\\
Histories with unserved energy per stage & $\geq 20$\\
Weight of the fitted value & $e/(e+20)$\\
Smoothing factor (log-odds) & $0.5$\\
KL divergence per stage & $\leq 0.5$\\
\addlinespace[2pt]
\multicolumn{2}{@{}l}{\textit{Outage sampling (Fig.~\ref{fig:nn}b, Section~\ref{sec:mixture})}}\\
Nominal mixture weight $\varepsilon$ & $0.1$\\
\midrule
\multicolumn{2}{@{}l}{\textit{Evaluation}}\\
Bootstrap replicates & 4{,}000\\
\bottomrule
\end{tabular}
\tablenote{All other implementation details are provided with the code.}
\end{table}

\subsection{Mixture With the Nominal Law}\label{sec:mixture}
Both CE and the network replace the nominal outage probabilities by modified ones. If a modification is poorly chosen, some outage histories become much less likely in the simulation than in reality, and the weights of these histories become very large. This risk is removed by defensive importance sampling~\cite[Sec.~9.11]{owen2013}, \cite{hesterberg1995}, in which each history is drawn from the nominal law with probability $\varepsilon$ and from the modified law $G$ otherwise,
\begin{equation}
Q=\varepsilon P+(1-\varepsilon)G,
\label{eq:mixtures}
\end{equation}
with $G=P_{\mathbf v}$ for CE and $G=P_{\mathbf h}$ for the proposed sampler. The choice between the two laws is made once for the whole history, and the likelihood ratio is computed for the mixture $Q$,
\begin{equation}
W_t^{Q}=\frac{1}{\varepsilon+(1-\varepsilon)\Lambda_t},\qquad
\Lambda_t=\frac{G(U_{1:t})}{P(U_{1:t})},
\label{eq:prefixdensity}
\end{equation}
where $\Lambda_t$ is the product of the ratios of modified to nominal status probabilities. Because $\Lambda_t\geq0$, every weight is at most $1/\varepsilon$, whatever $G$ is, so the weights are bounded without clipping, which would bias the estimate. With $\varepsilon=0.1$, the weights stay below 10 while 90\% of the histories are still drawn from the modified law. If the choice were repeated every hour instead, only the hourly factors would be bounded by $1/\varepsilon$, and the weight of a 72-hour history could grow up to $\varepsilon^{-72}$.

\subsection{Neural Correction}\label{sec:nn}
The CE probabilities of Section~\ref{sec:ce} are fixed for each condition and depend only on the previous status of each generator. The neural correction makes them depend on the current state of the system, through a network that is trained once on recorded histories and then reused for all conditions, as shown in Fig.~\ref{fig:nn}.

In every simulated hour, one value $\delta_{j,t}$ is returned by the network for each generator, and the CE odds of an outage are multiplied by $e^{\delta_{j,t}}\in[1/2,2]$,
\begin{equation}
\begin{aligned}
h_{j,t}&=\sigma\!\big(\logit(v_{j,t})+\delta_{j,t}\big),\\
\delta_{j,t}&=\log(2)\,\tanh\!\big(\phi_\theta(\mathbf z_t)_j\big),
\end{aligned}
\label{eq:correction}
\end{equation}
where $\sigma$ is the logistic function. With $\delta_{j,t}>0$, an outage is sampled more often, and $\delta_{j,t}=0$ reproduces CE. Given the incoming state, the statuses are sampled independently with probabilities $h_{j,t}$, which defines the corrected law $P_{\mathbf h}$. Only the sampling is changed, and the change is corrected exactly by the likelihood ratio.

The input vector $\mathbf z_t$ contains only information that is available before the transitions of hour $t$. It consists of 28 summaries of the incoming physical state, such as stored energy, demand, available capacity and remaining margins, the 93 incoming availability indicators, the 186 logits of the CE vector, which identify the condition, and 48 features of the net-demand profile over the remaining hours of the window, averaged in six-hour bins. The profile is a fixed input of the condition, and its known chronological values are used to guide the sampling, as in sequential CE simulation~\cite{gonzalez2011}. Because the generator chains are Markov and dispatch is causal, these 355 inputs describe a sufficient state, so a feed-forward network with layers 355--32--16--93 is used, and its final layer is initialized to zero, so that training starts exactly from CE.

The network is trained to minimize the second moment $M_2(\QNN)$ and thereby the variance of the estimate. Because the training histories are recorded under a fixed law $R$, this second moment is estimated off-policy by re-weighting the recorded histories, so that no new simulation or dispatch is required during training. For each recorded history,
\begin{equation}
Z^Q_R=\sum_{t=1}^{T}\ell_t\,W_t^Q\Big(\ell_t W_t^R+2\sum_{u>t}\ell_u W_u^R\Big),
\label{eq:m2}
\end{equation}
whose average over the recorded histories estimates $M_2(Q)$ without bias, provided that $R$, like $Q$, can generate every history that is possible under the nominal law. This is derived in the Appendix. In each product of two hourly losses, the candidate ratio $W_t^Q$ is attached to the earlier hour and the recording ratio $W_u^R$ to the later one, so all cross-hour products, which govern the variance of the accumulated EUE, are retained. A naive average of $(Y^Q)^2$ over the recorded histories would instead estimate $\E_R[(Y^Q)^2]$, which differs from $M_2(Q)$ unless $R=Q$.

Training histories are grouped by condition $k$, defined by a window and a storage rating, and recorded under $R_k=\QCE_k$. With $\widehat M_{2,k}(Q)$ the average of $Z^Q_{R_k}$ over the $n_k$ histories of condition $k$, the network is trained by minimizing
\begin{equation}
\begin{aligned}
\mathcal L(\theta)={}&\frac{1}{|\Ktr|}\sum_{k\in\Ktr}\frac{\widehat M_{2,k}(\QNN_\theta)}{\widehat M_{2,k}(\QCE_k)}\\
&+\frac{\kappa}{|\Ktr|}\sum_{k\in\Ktr}\frac{1}{n_kT|\Gset|}\sum_{i,t,j}\delta_{i,t,j}^2,
\end{aligned}
\label{eq:loss}
\end{equation}
with $\kappa=0.01$. The first term is the second moment relative to CE, which equals one at initialization, and the second term keeps the corrections small. The checkpoint with the lowest unpenalized ratio on separate selection conditions $\Ksel$ is kept, with early stopping, and the frozen network is evaluated only on independently generated histories, as summarized in Algorithm~\ref{alg:complete}.

\begin{algorithm}[!t]
\caption{Training and Independent Assessment}
\label{alg:complete}
\begin{algorithmic}[1]
\Require Profiles, physical model and initial states
\Statex \textit{Offline training (performed once)}
\State Prepare and freeze a CE vector $\mathbf v_k$ for every condition $k$
\State Record histories under $R_k$ for all conditions in $\Ktr\cup\Ksel$
\State Fit the normalizer on $\Ktr$ and zero the final layer
\For{epoch $=1,\dots,120$}
  \State Evaluate $\mathcal L(\theta)$ in~\eqref{eq:loss} on $\Ktr$ and take one Adam step
  \State Every 5 epochs, keep the best checkpoint on $\Ksel$
\EndFor
\State Freeze $\phi_\theta$ and the normalizer
\Statex \textit{Assessment of condition $k$ with $n$ independent paths}
\For{$i=1,\dots,n$}
  \State Draw $P$ w.p.\ $\varepsilon$ or $P_{\mathbf h}$, and initialize $U_0$, $E_0$, $Y_i$
  \For{$t=1,\dots,T$}
    \State Form $\mathbf z_t$ and compute $v_{j,t}$ by~\eqref{eq:ceprob} and $h_{j,t}$ by~\eqref{eq:correction}
    \State Sample $U_t$ and update the likelihood ratio
    \State Solve the dispatch to obtain $\ell_t$ and $E_t$
    \State $Y_i\leftarrow Y_i+\ell_t\,W_t^Q$ using~\eqref{eq:prefixdensity}
  \EndFor
\EndFor
\State \Return $\widehat\mu=\frac1n\sum_i Y_i$ and its standard error
\end{algorithmic}
\end{algorithm}

\section{Experimental Results}\label{sec:setup}
The experiments test whether a single network, trained once on a few conditions, makes CE sampling more efficient on conditions that it was not trained on, without affecting accuracy. To isolate the effect of the network, the proposed sampler (NN) is always compared with the CE sampler that it corrects, with the same CE vector, estimator, physical model and number of histories. The study is summarized in Table~\ref{tab:roles}. After the setup, the measures and the training, three evaluations are reported, namely transfer to unseen windows, other storage ratings and accuracy against crude MC, followed by the computational cost.

\begin{table*}[!t]
\caption{Study Design}
\label{tab:roles}
\centering\footnotesize
\setlength{\tabcolsep}{4.5pt}
\renewcommand{\arraystretch}{1.18}
\begin{tabular}{L{22mm}L{54mm}L{25mm}L{14mm}L{34mm}L{13mm}}
\toprule
Stage & Purpose & Window & Ratings & Histories & Results\\
\midrule
\rowcolor{black!12}\multicolumn{6}{l}{\textbf{Development}}\\
Training & Fit the network to lower the second moment & Jul 3, Aug 4 & S0, SE, SP & 16{,}384 per condition & Sec.~\ref{sec:results}\\
Selection & Choose the training epoch by early stopping & Jul 29 & S0, SE, SP & 16{,}384 per condition & Sec.~\ref{sec:results}\\
\rowcolor{black!12}\multicolumn{6}{l}{\textbf{Evaluation against CE}}\\
Transfer & Test the saving on unseen windows & Jun 28, Sep 3, Jul 20 & S0 & 262{,}144 per sampler & Table~\ref{tab:transfer}\\
Storage ratings & Test the same network for other ratings & Jun 28 & SE, SP & 262{,}144 per sampler & Table~\ref{tab:ratings}\\
Accuracy & Compare the EUE estimates with crude MC & Aug 4 & S0 & 65{,}536; crude MC: 3{,}948{,}800 & Table~\ref{tab:nominal}\\
\bottomrule
\end{tabular}
\tablenote[\textwidth]{Evaluations use new histories, equally many for both samplers.}
\end{table*}

\subsection{Setup}
The method is tested on an adapted version of the RTS-GMLC~\cite{barrows2020}, summarized in Table~\ref{tab:system}. Outages are modeled for the conventional units only, and one storage unit is studied in three ratings, a base rating S0, a rating SE with twice its energy capacity and a rating SP with twice its power.

\begin{table}[!t]
\caption{Test System}
\label{tab:system}
\centering\footnotesize
\setlength{\tabcolsep}{4pt}
\renewcommand{\arraystretch}{1.05}
\begin{tabular}{@{}L{30mm}L{11mm}L{13mm}L{22mm}@{}}
\toprule
Property & \multicolumn{3}{l}{Value}\\
\midrule
Network & \multicolumn{3}{l}{73 buses, 120 ac branches}\\
Units with outages & \multicolumn{3}{l}{93 thermal, hydro and nuclear, 9.08\,GW}\\
Mean time to failure & \multicolumn{3}{l}{450--2{,}940\,h}\\
Mean time to repair & \multicolumn{3}{l}{20--150\,h}\\
Units without outages & \multicolumn{3}{l}{60 wind and photovoltaic, 5.22\,GW}\\
Peak demand & \multicolumn{3}{l}{9.55\,GW, hourly profile}\\
Storage & \multicolumn{3}{l}{bus 313, round-trip efficiency $\eta^2=85\%$}\\
\midrule
Storage rating & Power $\bar p^{\mathrm S}$ & Energy $\bar E$ & Initial energy $E_0$\\
\midrule
S0 & 50\,MW & 150\,MWh & 75\,MWh\\
SE & 50\,MW & 300\,MWh & 150\,MWh\\
SP & 100\,MW & 150\,MWh & 75\,MWh\\
\bottomrule
\end{tabular}
\end{table}

\begin{figure}[!t]
\centering
\includegraphics[width=\columnwidth]{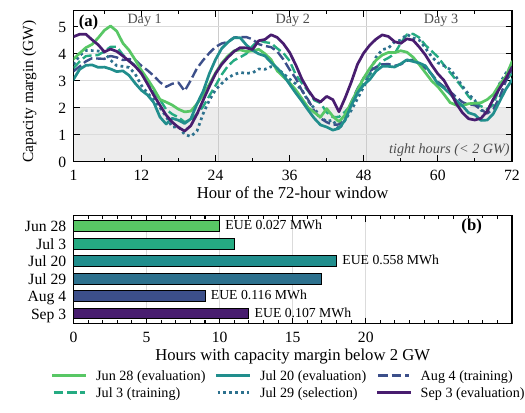}
\caption{Operating windows. (a) Capacity margin with all generators available. (b) Hours with a capacity margin below 2\,GW, with the EUE for rating S0 where it was estimated.}
\label{fig:windows}
\end{figure}

Each condition combines a 72-hour window with a storage rating. The capacity margin of an hour is the capacity available with no generator out, including the wind and photovoltaic output, minus the demand. Apart from network limits and storage, unserved energy occurs only when the capacity lost to outages exceeds this margin. Fig.~\ref{fig:windows} shows the capacity margin of the windows used. Each window contains tight evening hours with a capacity margin below 2\,GW, in which a shortage requires several coincident outages and is therefore rare. Such rare shortages require many histories in crude MC and are the case for which IS is intended. The windows differ in the number of tight hours and thus in severity.

Table~\ref{tab:roles} lists the stages of the study. In development, the network is trained on the CE histories of two windows, and its training epoch is chosen on those of a third. The frozen network is then compared with CE in three evaluations on newly generated histories. The first tests transfer with S0 on the three unseen windows. The second tests the other two storage ratings on one unseen window. The third checks accuracy against crude MC on a training window. The evaluation windows were examined earlier in the research, so they are unseen by the network but are not untouched holdouts.

In every condition, both samplers use the same frozen CE vector, and all settings are listed in Table~\ref{tab:settings}. The CE vectors of July~3 with S0 and of August~4 were prepared earlier with whole-history weights and all others with hour-by-hour weights, which affects only the quality of the CE baseline.

\subsection{Evaluation Measures}
Both samplers are unbiased, so they are compared by the precision that they reach with a given number of histories. Precision is measured by the coefficient of variation of the EUE estimate, the usual convergence measure in reliability studies~\cite{leitedasilva2010},
\begin{equation}
\mathrm{CoV}=\frac{s_Q}{\sqrt n\,\widehat\mu^Q},
\label{eq:cov}
\end{equation}
where $s_Q$ is the sample standard deviation of $Y^Q$ over the $n$ histories. Every evaluation condition is assessed with $2^{18}=262{,}144$ histories per sampler, simulated in independent blocks with separate random streams, which keeps the CoV of every CE estimate below 1\%. This precision, far beyond common stopping criteria, is used because the comparison concerns the variances of the two samplers, which are much harder to estimate than the EUE itself.

The number of histories needed for a given CoV is proportional to $s_Q^2$, so NN needs $\widehat\rho=s^2_{\mathrm{NN}}/s^2_{\mathrm{CE}}$ times as many histories as CE. The sample saving and the time saving of NN are therefore
\begin{equation}
1-\widehat\rho\qquad\text{and}\qquad 1-\widehat\rho\,c_{\mathrm{NN}}/c_{\mathrm{CE}},
\label{eq:saving}
\end{equation}
where $c$ is the simulation time per history~\cite{glynn1992}, and CE preparation and training are excluded.

A few large losses can dominate $s_Q^2$. Whether NN has the lower variance is therefore also checked with a more stable estimate, which evaluates the second moments~\eqref{eq:m2} of both samplers on the same $2n$ histories, drawn half by CE and half by NN~\cite{veach1995},
\begin{equation}
\widehat\Delta=\frac{1}{2n}\sum_{i=1}^{2n}\Big(Z^{\QNN}_{\bar R,i}-Z^{\QCE}_{\bar R,i}\Big),
\label{eq:delta}
\end{equation}
with the recording law $\bar R=\frac12(\QCE+\QNN)$. It estimates $V(\QNN)-V(\QCE)$ without additional simulation, so a negative $\widehat\Delta$ favors NN.

All intervals are obtained by bootstrap~\cite{efron1979} with 4{,}000 resamples. The two EUE estimates agree if the 95\% interval of their difference contains zero, and they are equivalent within $\pm5\%$ if the 90\% interval of their ratio lies within $[0.95,1.05]$.

\subsection{Training and Early Stopping}\label{sec:results}
\begin{figure}[!t]
\centering
\includegraphics[width=\columnwidth]{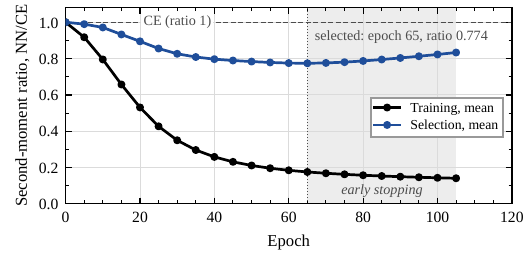}
\caption{Second-moment ratio of NN to CE during training, averaged over the training and over the selection conditions. Epoch 0 corresponds to CE.}
\label{fig:training}
\end{figure}

Fig.~\ref{fig:training} shows the second-moment ratio of NN to CE during training. The ratio decreases steadily on the six training conditions. On the three selection conditions, which are not used for fitting, it reaches its minimum of 0.774 at epoch 65 and then rises. This epoch is therefore selected by early stopping, and the selected network reduces the CE second moment by about 23\% on an unseen window.

\subsection{Transfer to Unseen Windows}\label{sec:transfer}
\begin{figure}[!t]
\centering
\includegraphics[width=\columnwidth]{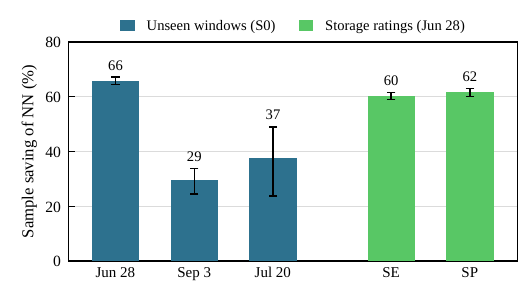}
\caption{Sample saving of NN relative to CE in the five evaluation conditions, with 95\% intervals.}
\label{fig:efficiency}
\end{figure}

Fig.~\ref{fig:efficiency} summarizes the sample savings in the five evaluation conditions. NN needed fewer histories than CE in every condition, the more stable estimate~\eqref{eq:delta} favored NN in each of them, and the EUE estimates of NN and CE agreed and were equivalent within $\pm5\%$, with the 90\% intervals of their ratio inside $\pm3\%$.

The first evaluation asks whether the network improves CE on windows that were not used in its development. Table~\ref{tab:transfer} lists the results for rating S0. On June~28, NN reached the precision of CE with 66\% fewer histories, and on the more severe windows of September~3 and July~20 with 29\% and 37\% fewer. As Fig.~\ref{fig:windows} shows, the tight hours of June~28 are as shallow as those of the training windows, whereas on September~3 and July~20 the capacity margin falls further, as on the selection window. The network therefore transfers best to windows that resemble its training conditions, and it still gives a substantial saving where they differ.

\begin{table}[!t]
\caption{Transfer to Unseen Windows, Storage Rating S0}
\label{tab:transfer}
\centering\footnotesize
\setlength{\tabcolsep}{3.6pt}
\renewcommand{\arraystretch}{1.1}
\begin{tabular}{@{}lcccccc@{}}
\toprule
 & \multicolumn{2}{c}{EUE ($10^{-3}$\,MWh)} & \multicolumn{2}{c}{CoV (\%)} & \multicolumn{2}{c}{Saving of NN (\%)}\\
\cmidrule(lr){2-3}\cmidrule(lr){4-5}\cmidrule(l){6-7}
Window & CE & NN & CE & NN & Value & 95\% interval\\
\midrule
Jun 28 & 26.6 & 26.8 & 0.90 & 0.52 & \textbf{65.9} & 64.5 to 67.1\\
Sep 3 & 106.6 & 106.0 & 0.73 & 0.61 & \textbf{29.4} & 24.5 to 33.9\\
Jul 20 & 558.2 & 560.7 & 0.64 & 0.50 & \textbf{37.5} & 23.7 to 49.0\\
\bottomrule
\end{tabular}
\tablenote{262{,}144 histories per sampler. CoV of the EUE estimate as in~\eqref{eq:cov}.}
\end{table}

\subsection{Other Storage Ratings}\label{sec:ratings}
The second evaluation asks whether the same network also serves other storage ratings. On June~28, the ratings SE and SP were evaluated with their own CE vectors, and Table~\ref{tab:ratings} compares them with S0 on the same window. With savings of 60\% for SE and 62\% for SP, close to the 66\% for S0, one network served all three ratings without retraining.

\begin{table}[!t]
\caption{Storage Ratings on June 28}
\label{tab:ratings}
\centering\footnotesize
\setlength{\tabcolsep}{3.6pt}
\renewcommand{\arraystretch}{1.1}
\begin{tabular}{@{}lcccccc@{}}
\toprule
 & \multicolumn{2}{c}{EUE ($10^{-3}$\,MWh)} & \multicolumn{2}{c}{CoV (\%)} & \multicolumn{2}{c}{Saving of NN (\%)}\\
\cmidrule(lr){2-3}\cmidrule(lr){4-5}\cmidrule(l){6-7}
Rating & CE & NN & CE & NN & Value & 95\% interval\\
\midrule
S0 & 26.6 & 26.8 & 0.90 & 0.52 & \textbf{65.9} & 64.5 to 67.1\\
SE & 25.7 & 25.7 & 0.76 & 0.48 & \textbf{60.2} & 58.9 to 61.5\\
SP & 21.3 & 21.4 & 0.83 & 0.51 & \textbf{61.6} & 60.2 to 63.0\\
\bottomrule
\end{tabular}
\tablenote{262{,}144 histories per sampler. The S0 row is the June 28 row of Table~\ref{tab:transfer}.}
\end{table}

\subsection{Accuracy Against Crude Monte Carlo}\label{sec:accuracy}
The third evaluation asks whether the IS estimates are correct, by comparing them with an independent crude MC estimate on August~4. Because this is a training window, it checks accuracy on new histories rather than transfer. Table~\ref{tab:nominal} shows that both IS estimates lie well within the uncertainty of crude MC, so neither sampler introduces a visible bias. They are also far more precise. With 60 times fewer histories than crude MC, NN reaches a CoV about four times smaller, and it needs 70\% fewer histories than CE, which is itself already much more efficient than crude MC.

\begin{table}[!t]
\caption{Accuracy Against Crude MC, August 4 With Storage Rating S0}
\label{tab:nominal}
\centering\footnotesize
\setlength{\tabcolsep}{4pt}
\renewcommand{\arraystretch}{1.1}
\begin{tabular}{@{}lrrr@{}}
\toprule
Quantity & Crude MC & CE & NN\\
\midrule
Histories & 3{,}948{,}800 & 65{,}536 & 65{,}536\\
Histories with unserved energy & 1{,}805 & 7{,}272 & 21{,}598\\
EUE ($10^{-3}$\,MWh) & 116.4 & 116.0 & 116.6\\
CoV of the EUE estimate (\%) & 4.23 & 2.00 & \textbf{1.08}\\
Variance per history (MWh$^2$) & 95.74 & 0.3522 & \textbf{0.1046}\\
Difference from crude MC ($10^{-3}$\,MWh) & -- & $-0.4$ & $+0.2$\\
\bottomrule
\end{tabular}
\end{table}

\subsection{Computational Cost}\label{sec:cost}
The correction adds work in every simulated hour, namely the computation of the inputs and one forward evaluation of the network. Table~\ref{tab:cost} lists the measured simulation time per history for each evaluated condition, which covers this work together with the dispatch and the likelihood ratios, and the resulting savings. NN takes 4--5\% longer per history than CE, because about 95\% of the time is spent on the physical dispatch, which is the same for both samplers. Since NN needs far fewer histories for the same precision, its total simulation time is nevertheless much lower, and the time saving is only slightly smaller than the sample saving.

One-time costs are not included. The network is trained once, in 74\,min, and then serves all conditions, its development histories are ordinary CE simulations, and the CE vectors are needed by both samplers.

\begin{table}[!t]
\caption{Simulation Time and Savings at Equal Precision}
\label{tab:cost}
\centering\footnotesize
\setlength{\tabcolsep}{5pt}
\renewcommand{\arraystretch}{1.1}
\begin{tabular}{@{}lcccc@{}}
\toprule
 & \multicolumn{2}{c}{Time per history (s)} & \multicolumn{2}{c}{Saving of NN (\%)}\\
\cmidrule(lr){2-3}\cmidrule(l){4-5}
Run & CE & NN & Histories & Total time\\
\midrule
Jun 28, S0 & 1.49 & 1.56 & 65.9 & \textbf{64.2}\\
Jun 28, SE & 1.67 & 1.74 & 60.2 & \textbf{58.6}\\
Jun 28, SP & 1.67 & 1.74 & 61.6 & \textbf{60.0}\\
Sep 3 & 1.15 & 1.21 & 29.4 & \textbf{25.7}\\
Jul 20 & 1.18 & 1.24 & 37.5 & \textbf{34.3}\\
Aug 4 & 1.42 & 1.49 & 70.3 & \textbf{69.0}\\
\bottomrule
\end{tabular}
\end{table}

\section{Discussion}\label{sec:discussion}
The proposed correction acts only on the sampling distribution, leaving the physical model and the estimator unchanged. The reported savings therefore stem entirely from the selection of more informative outage histories, while the EUE estimate remains unbiased. This also makes the correction straightforward to adopt, as it can be added to an established CE sampler without altering the adequacy model or its validation.

These savings were obtained with a network trained on only two windows, so more diverse training windows promise further gains. The method can also be extended to longer horizons, other storage policies and correlated outages, and the CE vectors can be prepared jointly with the correction.

\section{Conclusion}\label{sec:conclusion}
This paper presented a neural correction of CE importance sampling for chronological adequacy assessment with storage. A small network adjusts the CE outage probabilities to the current state of the system, while physical dispatch and exact likelihood ratios keep the EUE estimate unbiased. The network is trained once, on recorded CE histories, by minimizing an off-policy estimate of the chronological second moment. On an adapted RTS-GMLC system, the trained network reduced the number of histories needed for a given precision on every unseen window, by up to 66\%, at about 5\% extra time per history, and its estimate agreed with a large crude MC reference. The gain was largest on windows that resemble the training conditions. A single learned correction can therefore make chronological adequacy assessment considerably cheaper without changing the adequacy model.

\section*{Data and Code Availability}
The code, inputs, CE vectors, frozen network, a finite-state prevalidation and the results behind all tables and figures are publicly available at \url{https://github.com/DoganUrgun/neural-ce-adequacy}. The RTS-GMLC data are used under their data-use notice, with credit to DOE/NREL/ALLIANCE.

\appendix[Derivation of the Off-Policy Second Moment]\label{app:proof}
{\allowdisplaybreaks
This appendix shows that the average of $Z^Q_R$ in~\eqref{eq:m2} over histories recorded under $R$ is an unbiased estimate of $M_2(Q)=\E_Q[(Y^Q)^2]$, as used in Section~\ref{sec:nn}. The likelihood ratios are $W_t^Q=P(U_{1:t})/Q(U_{1:t})$ and $W_t^R=P(U_{1:t})/R(U_{1:t})$. Both $Q$ and $R$ can generate every history that is possible under $P$, each loss $\ell_t$ depends only on $U_{1:t}$, and all expectations are finite because the losses and likelihood ratios are bounded. The derivation rests on a change of measure. Let $g$ be any function of $U_{1:u}$ for some $u\leq T$. Summation over the histories $x_{1:u}$ of the first $u$ hours gives
\begin{equation}
\E_Q\!\left[g\,W_u^Q\right]=\sum_{x_{1:u}:\,Q(x_{1:u})>0} g(x_{1:u})\,P(x_{1:u})=\E_P[g], \label{eq:com1}
\end{equation}
because $Q(x_{1:u})$ cancels and every history with $P(x_{1:u})>0$ can be generated by $Q$. In the same way,
\begin{equation}
\E_P[g]=\E_R\!\left[g\,W_u^R\right]. \label{eq:com2}
\end{equation}

The squared weighted loss of one history expands into hourly products,
\begin{equation}
\big(Y^Q\big)^2=\sum_{t=1}^{T}\ell_t^2\big(W_t^Q\big)^2+2\sum_{t=1}^{T}\sum_{u=t+1}^{T}\ell_t\ell_u\,W_t^Q W_u^Q. \label{eq:expand}
\end{equation}
For $t\leq u$, the product $g=\ell_t\ell_u W_t^Q$ depends only on $U_{1:u}$, so~\eqref{eq:com1} and then~\eqref{eq:com2} give
\begin{equation}
\E_Q\!\left[\ell_t\ell_u\,W_t^Q W_u^Q\right]=\E_R\!\left[\ell_t\ell_u\,W_t^Q W_u^R\right]. \label{eq:term}
\end{equation}

Taking the expectation of~\eqref{eq:expand} under $Q$ and applying~\eqref{eq:term} to the squared terms ($u=t$) and to the cross terms ($u>t$) gives
\begin{align}
M_2(Q)&=\sum_{t=1}^{T}\E_R\!\left[\ell_t^2\,W_t^Q W_t^R\right]\nonumber\\
&\quad+2\sum_{t=1}^{T}\sum_{u=t+1}^{T}\E_R\!\left[\ell_t\ell_u\,W_t^Q W_u^R\right],
\end{align}
which equals $\E_R[Z^Q_R]$ once the terms of each hour $t$ are collected as in~\eqref{eq:m2}.
}

\bibliographystyle{IEEEtran}
\bibliography{references}
\end{document}